\documentclass[11pt]{article}
\usepackage[margin=2.2cm]{geometry}
\usepackage{amsmath,amssymb,amsthm,braket,booktabs,bm}
\usepackage{algorithm,algpseudocode}
\usepackage{graphicx}
\usepackage{xcolor}
\usepackage[numbers,sort&compress]{natbib}
\usepackage[colorlinks=true,linkcolor=blue!50!black,citecolor=blue!50!black,urlcolor=blue!50!black]{hyperref}
\usepackage{caption}
\renewcommand{\thesection}{\Roman{section}}

\makeatletter\renewcommand{\p@subsection}{\thesection\,}\makeatother
\newtheorem{proposition}{Proposition}
\newcommand{\Zo}{Z_{0}}
\newcommand{\bfz}{\mathbf{0}}

\title{QU-MERGE: A Unitary Parallel Quantum State Preparation Algorithm}

\author{Archie Butterworth$^{1}$, Jens Renders$^{1}$, Jingbo B.\ Wang$^{1,*}$\\[4pt]
\small $^1$Centre for Quantum Information, Simulation and Algorithms,\\
\small The University of Western Australia, Perth, Australia\\
\small $^*$jingbo.wang@uwa.edu.au}
\date{}

\begin{document}
\maketitle
\begin{abstract}
Preparing an amplitude-encoded quantum state is a costly input step for many quantum algorithms. Optimisation-based methods can find shallow preparation circuits for small states, but often stall on large datasets. This motivates splitting the data into segments, preparing each one separately and merging the results. 
Existing merging schemes rely on mid-circuit measurement and feedforward, and some succeed only probabilistically. This also makes them non-unitary, so they cannot be used directly in algorithms that require the inverse of the state preparation circuit. Here we introduce QU-MERGE, a unitary merging protocol that succeeds with certainty and requires no measurement or feedforward. Each segment can be prepared by any unitary circuit. Controlling that circuit on a single flag qubit adds only a constant-factor overhead in gate count. For $M=2^m$ segments of $n$ qubits and a chosen number $K=2^k$ of reusable preparation registers, with $1\le K\le M$, QU-MERGE uses $O(nK+m)$ qubits and has depth $O(\frac{M}{K}d_{\mathrm{load}}+M+nK)$, where $d_{\mathrm{load}}$ is the depth of the deepest controlled segment circuit. The number of registers can therefore be chosen to suit the available hardware, trading qubits for depth. In the absence of hardware noise, the merge is exact: the final fidelity is determined entirely by the segment preparations, and all ancillas and additional registers are returned to  $\ket{0}$, leaving them free for reuse in subsequent computation. 
\end{abstract}
\section{Introduction}
Many quantum algorithms, including those for linear systems
\cite{harrow2009quantum}, principal component analysis \cite{lloyd2014quantum}
and recommendation systems \cite{kerenidis2017quantum}, promise an advantage over classical computation
\cite{montanaro2016quantum}. However, they 
assume that their
input $\bm x\in\mathbb{C}^{D}$ is available as an amplitude-encoded quantum state:
\begin{equation}
\ket{\bm x}=\frac{1}{\|\bm x\|}\sum_{y=0}^{D-1}x_y\ket{y}.
\end{equation}
In some cases the cost of preparing such a state dominates the end-to-end cost of
a quantum algorithm, and may even remove the quantum advantage
\cite{aaronson2015read,ciliberto2018quantum,tang2021quantum}.

Existing methods can be broadly divided into two classes: analytic
and optimisation-based. Analytic constructions for general state preparation are
agnostic to the structure of the state being prepared, and as such necessarily
require a number of gates exponential in the number of qubits
\cite{plesch2011quantum,Mottonen2004-mk}, with different schemes offering
trade-offs between depth and ancilla qubits \cite{yuan2023optimal}. Analytic
options also exist for datasets that contain certain structure, such as sparsity
\cite{gleinig2021efficient}, low rank \cite{araujo2021low} or certain functional
forms \cite{Grover2002-kj,zylberman2024efficient,gonzalez2024efficient}, but real
datasets that will be relevant in the era of practical quantum computing are not
guaranteed to have such nice structural properties.

Optimisation-based methods, especially those using tensor networks
\cite{orus2014practical,bridgeman2017hand}, are a popular way to find shallow circuits for state preparation
\cite{ran2020encoding,melnikov2023quantum,rudolph2024decomposition,green2025quantum,green2026quantum}.
They fit a parametrised circuit, often with a tensor-network ansatz, to the target state, and so can exploit approximate structure that is not known in advance. They are effective for small states and for states with limited entanglement. However,
training parametrised quantum circuits is NP-hard in general
\cite{bittel2021nphard}, and as the state becomes larger the optimisation
landscape can become harder to navigate \cite{mcclean2018barren}. For large
datasets the optimisation can therefore stall before reaching a useful fidelity.

A natural solution is to split a large dataset into segments small enough for optimisation-based methods to find efficient circuits. Access to state preparation circuits for
segments of the data does not directly lead to an efficient circuit for the full
state, however. Either the segment circuits are applied one after another on a single
register, each controlled on the index, which prevents them from being run in parallel,
or they are run on separate registers, which does not by itself create the desired
quantum state.

Two recent methods address this ``merging problem'': constructing the full state from efficiently prepared segments.  Building on the
divide-and-conquer algorithm of Araujo \emph{et al.} \cite{araujo2021divide}, whose
output remains entangled with its ancillas, Nmaju \emph{et al.}
\cite{nmaju2026-hj} use measurements to disentangle the ancillas, and propose a
combine-and-conquer scheme in which segments prepared by any method are merged in
pairs along a binary tree. Each two-segment merge succeeds with certainty, but
requires multiple rounds of adaptive measurement, and the binary tree structure can
require many ancilla qubits. Q-MERGE \cite{butterworth2026qmerge} can instead merge
$M$ segments at once using a single measurement round, or measure and reuse its
registers immediately when fewer qubits are available. This allows $M=2^m$ segments
of $n$ qubits to be merged using as few as $2n+m+1$ qubits, compared with
$\Theta(m^2+mn)$ for the binary tree. Combined with a state-of-the-art tensor
network optimiser \cite{green2025quantum}, Q-MERGE reduced the infidelity on an
ultrasound dataset by more than six orders of magnitude compared with preparing the
whole state using the same optimiser at the same circuit depth.

The flexibility offered by Q-MERGE comes at a cost, though. Following the
measurements, a block encoding must be applied to correct the segment weights, and this succeeds only with some probability. Preconditioning the data mitigates the problem, but the success probability still decays slowly with the number of segments for Haar-random states. Additionally, both Q-MERGE and the combine-and-conquer method
involve mid-circuit measurement and feedforward. The measurements make them
non-unitary, and many quantum algorithms, such as amplitude amplification and
estimation \cite{brassard2002amplitude}, require a unitary state preparation circuit
and its inverse, which these merging schemes do not provide.

In this work we introduce QU-MERGE, a unitary version of the Q-MERGE protocol that
succeeds with certainty and requires no measurement, feedforward or preconditioning.
Given circuits preparing segments of the full dataset, we control each segment circuit on a single qubit, at a constant-factor overhead in gate count, to obtain a fully unitary and deterministic state preparation circuit. QU-MERGE retains the flexible
spacetime trade-off that Q-MERGE offers. With $K=2^k$ preparation registers, where
$1\le K\le M$ is chosen to suit the available hardware, it uses $O(nK+m)$ qubits
and has depth
\begin{equation}
O\!\left(\frac{M}{K}\,d_{\mathrm{load}}+M+nK\right),
\end{equation}
where $d_{\mathrm{load}}$ is the depth of the deepest controlled segment circuit.
Additional qubits can therefore be used to load more segments in parallel, reducing
the loading depth by a factor of $K$. The remaining cost of the merge, $O(M+nK)$, is
at most $O(Mn)$, so it stays linear in both the number of segments and the number of
qubits per segment, matching the $O(Mn+M(\log\log M)^3)$ merge depth of Q-MERGE or
improving on it when $K\ll M$. Its output can be
used directly as a subroutine in larger quantum algorithms. QU-MERGE also keeps the freedom to choose the best
state preparation method for each segment of data. 
The two protocols are therefore complementary: QU-MERGE suits applications that need coherent inversion or a unitary subroutine, whereas Q-MERGE avoids the overhead of controlled segment circuits when measurement and feedforward are available.

QU-MERGE builds on two known tools: unary iteration \cite{babbush2018encoding}, which
applies indexed unitaries using a single control qubit each, and the SelectSwap network
\cite{low2024trading}, which trades qubits for depth when loading classical data. Here
we apply this structure to segment preparation circuits rather than bit strings. Because
each segment is loaded only on its own branch, no garbage is left in the other
registers, and they can be reused without uncomputing the segment circuits.

\section{Methods}
Any quantum state can be written as
\begin{equation}
\ket{\psi}=\sum_{i=0}^{M-1}\sigma_i\,\ket{i}_I\ket{\psi_i}, \label{eq:target}
\end{equation}
where the full state vector has been split into $M=2^m$ normalised segments $\ket{\psi_i}$ of length $N=2^n$, with weights $\sigma_i\ge0$, $\sum_i\sigma_i^2=1$.
QU-MERGE prepares this state in three steps.
First, the weights are loaded onto an $m$-qubit index register $I$.
Second, the segments are loaded in $M/K$ batches onto $K=2^k$ preparation registers $A_0,\dots,A_{K-1}$ of $n$ qubits. Segment $i=bK+j$, with $0\le j<K$, is loaded in batch $b$ on $A_j$, so the low $k$ bits of $i$ choose the register and the high bits choose the batch.
In each batch a one-hot flag qubit $F_j$ is computed from the index so that it equals $1$ only on branch $bK+j$, and the segment is prepared on $A_j$ by a circuit controlled on that single flag.
Since this loading step is the identity whenever its flag is off, each segment is written only on its own branch, and the preparation registers can be reused by the next batch without being reset.
Finally, a network of CNOT and Toffoli gates merges every segment into $A_0$.
Every step is unitary, so the method succeeds with certainty and returns all ancillas to $\ket0$.

\subsection{The algorithm}

\begin{algorithm}[h]
\caption{QU-MERGE with $K$ preparation registers}
\label{alg:qumerge}
\begin{algorithmic}[1]
\Require circuits $U_i$ with $U_i\ket{0^n}=\ket{\tilde\psi_i}\approx\ket{\psi_i}$; segment weights $\sigma_i$
\Ensure $\sum_i\sigma_i\ket{i}_I\ket{\tilde\psi_i}_{A_0}$, with all other registers in $\ket0$
\State Prepare $\sum_i\sigma_i\ket{i}_I$
\For{$b=0,\dots,M/K-1$}
  \State \textbf{Flag:} on each branch $i$, set $F_j=\delta_{i,\,bK+j}$ for $j=0,\dots,K-1$
  \State \textbf{Load:} on every $A_j$ in parallel, apply $U_{bK+j}$ controlled on $F_j$
  \State \textbf{Unflag:} reset the flags
\EndFor
\State \textbf{Merge:} move each branch's segment into $A_0$ (\ref{app:merge})
\end{algorithmic}
\end{algorithm}

\begin{figure}[t]
\centering
\includegraphics[width=\linewidth]{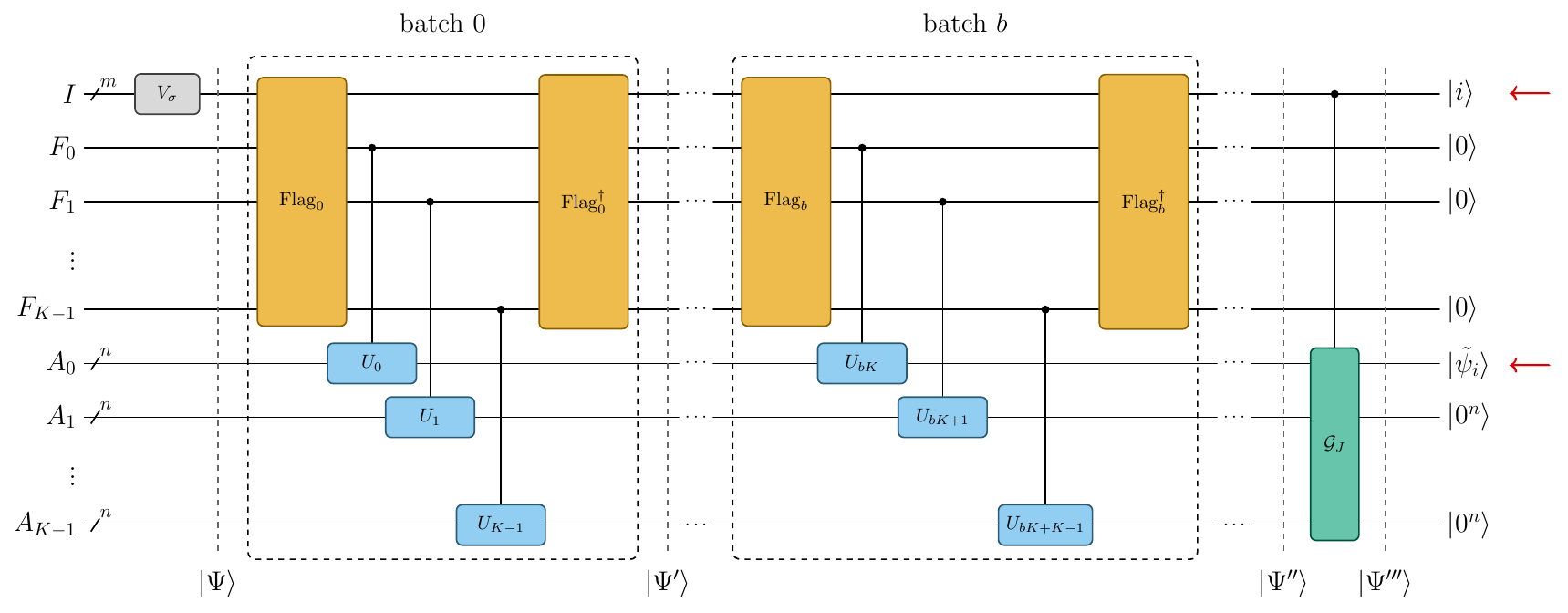}
\caption{General QU-MERGE circuit with $K$ preparation registers and $M/K$ batches. Grey: $V_\sigma$ prepares the index $\sum_i\sigma_i\ket{i}$. Orange: $\mathrm{Flag}_b$ sets $F_j=\delta_{i,\,bK+j}$ on branch $i$ and $\mathrm{Flag}_b^\dagger$ resets it (\ref{app:flags}). Blue: the segment circuit $U_{bK+j}$ on register $A_j$, controlled by flag $F_j$ only; the loading steps of a batch act on different registers and run in parallel, and are drawn staggered for clarity. Green: the merge $\mathcal{G}_J$, controlled by the low index bits $J$ (\ref{app:merge}). Every batch reuses the same preparation registers. The prepared state $\sum_i\sigma_i\ket{i}_I\ket{\tilde\psi_i}_{A_0}$ is held on $I$ and $A_0$ (red arrows), and every other register ends in $\ket0$ and can be reused. The dashed lines mark the states of Eqs.~\eqref{eq:Psi}--\eqref{eq:Psi3}.}
\label{fig:general}
\end{figure}

\begin{figure}[t]
\centering
\includegraphics[width=0.85\linewidth]{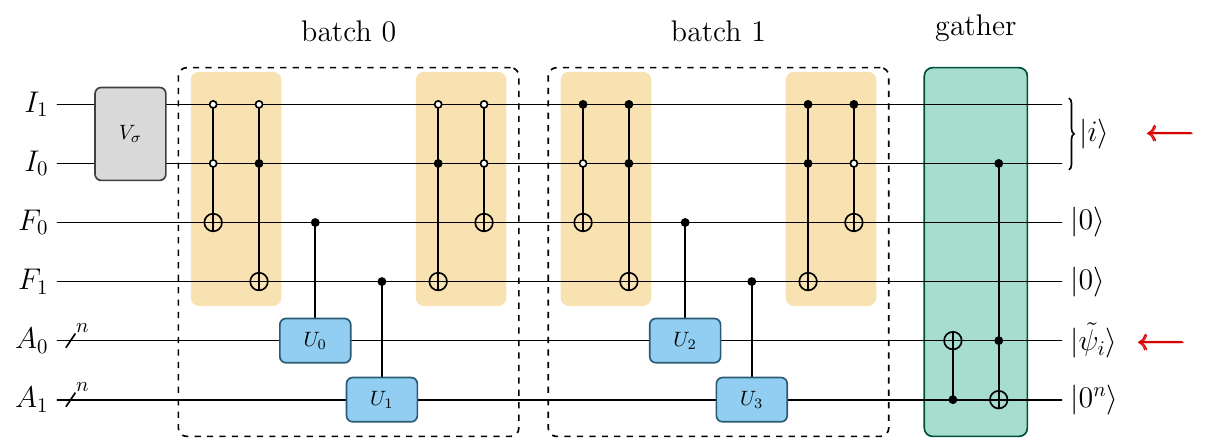}
\caption{Example with $M=4$ segments and $K=2$ preparation registers. $V_\sigma$ prepares $\sum_i\sigma_i\ket{i}$ on the index bits $I_1I_0$. In each batch two Toffoli gates set the flags $F_j=\delta_{i,\,2b+j}$ (open circles control on $0$), each preparation register receives its segment circuit controlled by its own flag, and the same Toffoli gates reset the flags. Batch $b=0$ loads segments 0 and 1, and batch $b=1$ loads segments 2 and 3 into the same two registers, without resetting them. The merge is a bitwise CNOT from $A_1$ into $A_0$ followed by bitwise Toffoli gates controlled by $I_0$ and $A_0$ that clear $A_1$.}
\label{fig:circuit}
\end{figure}

Figure~\ref{fig:general} shows the general circuit, and Fig.~\ref{fig:circuit} a gate-level example for $M=4$ and $K=2$. We follow the state through Fig.~\ref{fig:general}.
After the index preparation, every flag and preparation register is empty,
\begin{equation}
\ket{\Psi}=\sum_{i=0}^{M-1}\sigma_i\,\ket{i}_I\ket{\bfz}_F\bigotimes_{s=0}^{K-1}\ket{0}_{A_s}. \label{eq:Psi}
\end{equation}
Batch $0$ sets $F_j=\delta_{i,j}$, so exactly one flag is on in each of the first $K$ branches and none is on elsewhere. By Eq.~\eqref{eq:loadcond}, register $A_j$ receives $\ket{\tilde\psi_j}$ on branch $j$ and is untouched on every other branch, and unflagging gives
\begin{equation}
\ket{\Psi'}=\sum_{j=0}^{K-1}\sigma_j\,\ket{j}_I\ket{\bfz}_F\ket{\tilde\psi_j}_{A_{j}}\otimes\bigotimes_{s\neq j}\ket{0}_{A_s}\;+\sum_{i=K}^{M-1}\sigma_i\,\ket{i}_I\ket{\bfz}_F\bigotimes_{s=0}^{K-1}\ket{0}_{A_s}. \label{eq:Psi1}
\end{equation}
Each later batch $b$ does the same for branches $bK,\dots,(b+1)K-1$. On branches loaded by earlier batches every flag is off, so the previously loaded segments remain untouched, even though their registers are reused. After all $M/K$ batches we obtain the state
\begin{equation}
\ket{\Psi''}=\sum_{i=0}^{M-1}\sigma_i\,\ket{i}_I\ket{\bfz}_F\ket{\tilde\psi_i}_{A_{i\bmod K}}\otimes\bigotimes_{s\neq i\bmod K}\ket{0}_{A_s}, \label{eq:Psi2}
\end{equation}
with each segment in the register given by the low bits of $i$. Finally, to move all the segments onto the same register $A_0$ to create the desired weighted stack, we implement a merge operation $\mathcal{G}_J$ (\ref{app:merge}), controlled by these low bits, producing
\begin{equation}
\ket{\Psi'''}=\Big(\sum_{i=0}^{M-1}\sigma_i\,\ket{i}_I\ket{\tilde\psi_i}_{A_0}\Big)\otimes\ket{\bfz}_F\otimes\bigotimes_{s=1}^{K-1}\ket{0}_{A_s}. \label{eq:Psi3}
\end{equation}
This is the target state of Eq.~\eqref{eq:target} with every segment replaced by its prepared version. It factorises exactly, so $I$ and $A_0$ alone hold the prepared state, and the remaining registers can be reused without measurement or post-selection.

\begin{proposition}\label{prop:correct}
Algorithm~\ref{alg:qumerge} prepares $\sum_i\sigma_i\ket{i}_I\ket{\tilde\psi_i}_{A_0}$ with all preparation registers, flags and ancillas returned to $\ket0$, where $\ket{\tilde\psi_i}=U_i\ket{0^n}$.
\end{proposition}

The proof follows the batches one at a time using Eq.~\eqref{eq:loadcond} (\ref{app:proof}).
The prepared state has fidelity $\mathcal{F}=\big|\sum_i\sigma_i^2\braket{\psi_i|\tilde\psi_i}\big|^2$ with the target. Because $U_i$ is controlled, its global phase becomes a relative phase between branches. Choosing it so that each overlap $\braket{\psi_i|\tilde\psi_i}$ is real and positive gives $\mathcal{F}=(\sum_i\sigma_i^2\sqrt{\mathcal{F}_i})^2$, where $\mathcal{F}_i$ is the fidelity of segment $i$.

\subsection{Loading a segment on one branch}\label{sec:load}

Loading each segment $\ket{\psi_i}$ requires a state preparation operator conditional on the single flag qubit
\begin{equation}
\Lambda_F(U_i)=\ket0\!\bra0_F\otimes I+\ket1\!\bra1_F\otimes U_i ,
\label{eq:flag}
\end{equation}
which can be achieved in multiple ways.
The loading step does not have to equal $\Lambda_F(U_i)$ on every input. It only needs to satisfy
\begin{equation}
\ket0_F\ket{\phi}\mapsto\ket0_F\ket{\phi}\ \text{ for every }\ket\phi,
\qquad
\ket1_F\ket{0^n}\mapsto\ket1_F\ket{\tilde\psi_i},
\label{eq:loadcond}
\end{equation}
since a register is always empty when its flag is on. The first condition must hold \emph{exactly}, because the register may already hold a segment from an earlier batch. The target state itself can still be approximated, by preparing approximations $\ket{\tilde\psi_i}$ at the segment level.

\paragraph{Full control.}
The simplest choice is to control $U_i$ gate by gate: each rotation becomes a controlled rotation, each CNOT a Toffoli, and each two-qubit gate a controlled two-qubit gate.
Because the flag reduces the control to a single qubit, this introduces only a constant-factor overhead in gate count.
Controlling every gate on the same flag qubit would run them one after another, however, which can
increase the depth by a factor of $O(n)$. To avoid this, the flag is first copied onto
$n-1$ ancillas by a CNOT tree of depth $\lceil\log_2 n\rceil$, and uncopied afterwards. Gates on
different qubits then use different copies, so a segment circuit of depth $d_U$ is loaded in
depth $O(d_U+\log n)$. This adds $2(n-1)$ CNOT gates per segment and $K(n-1)$ ancillas in total, so the
qubit count remains $O(nK+m)$. The same applies to the diagonal form below. The CNOT counts quoted in this section do not include these copies.

\paragraph{Diagonal entanglers.}
Many compact circuits, including hardware-efficient variational circuits, contain only single-qubit gates and gates that are diagonal in the computational basis, such as CZ. For these it suffices to control the single-qubit gates. Write the diagonal gates of $U_i$ as $D_1,\dots,D_{E}$, with $D_e\ket{0^n}=\ket{0^n}$, and let $W_i=\prod_eD_e$ (diagonal gates commute, so the order does not matter). The loading step applies $W_i^\dagger$, then $U_i$ with every single-qubit gate controlled on the flag and every diagonal gate left uncontrolled. With the flag off only the diagonal gates act, so the step is $W_iW_i^\dagger=I$ whatever the register holds. With the flag on it is $U_iW_i^\dagger$, which maps $\ket{0^n}$ to $U_i\ket{0^n}$ because $W_i^\dagger\ket{0^n}=\ket{0^n}$. This differs from $\Lambda_F(U_i)$ only on flag-on branches whose register is not empty, which never occur, so Eq.~\eqref{eq:loadcond} still holds. Consecutive single-qubit gates on a qubit merge into one controlled gate of two CNOTs, so the step costs
\begin{equation}
C^{\mathrm{load}}_i=2R_i+E_i+|W_i|
\end{equation}
CNOT gates, where $R_i$ is the number of runs of single-qubit gates, $E_i$ the number of CZ gates, and $|W_i|\le E_i$ the number of CZ gates in $W_i^\dagger$ (the pairs acted on an odd number of times). This avoids the Toffoli gates of full control.
Any circuit can be brought to this form, since a CNOT is a CZ between Hadamard gates, but for circuits built from general two-qubit gates, controlling each two-qubit gate as a whole can be cheaper.

\paragraph{Controlled preparation using reflections.}\label{sec:axis}
Alternatively, a Householder reflection \cite{householder1958unitary} avoids controlling the segment circuit at all. If $P_i$ prepares $\ket{h_i}\propto\ket{\psi_i}-\ket0$, then $P_i\Zo P_i^\dagger$, with $\Zo=I-2\ket0\!\bra0$, maps $\ket0$ to $\ket{\psi_i}$ up to a phase, which is restored by a phase gate on the flag. Controlling only $\Zo$ on the flag then satisfies Eq.~\eqref{eq:loadcond}, since $P_iP_i^\dagger=I$ (\ref{app:reflection}). This costs $2C_i+6n-5$ CNOT gates per segment, where $C_i$ is the CNOT count of $P_i$, but $\ket{h_i}$ can be much harder to compile than $\ket{\psi_i}$, especially for variational methods such as the Schmidt Spectrum Optimisation (SSO) introduced by Green, Snow and Wang \cite{green2025quantum}, so the choice can be made segment by segment.

\subsection{Cost}
Apart from the segment-level preparation, the circuit is the same for any state-preparation subroutine. For $2\le K<M$ it uses
\begin{equation}
N_{\mathrm{CNOT}}=\sum_iC^{\mathrm{load}}_i+9M-\frac{M}{K}+4n(K-1)-14 \label{eq:cnot}
\end{equation}
CNOT gates and $Kn+2m-k+K-1$ qubits, plus any ancillas the loading steps need (\ref{app:cost}), where $C^{\mathrm{load}}_i$ is the CNOT count of the controlled segment-level preparation. The depth has two main contributions: the $M/K$ batches, each costing the depth of the controlled segment-level preparation on top of the flagging stage, and the final merge, whose depth grows as $nK/2$.

\paragraph{Choosing $K$.}
The gate count depends on $K$ mainly through the merge term $4n(K-1)$. Increasing $K$ reduces the number of batches as $M/K$ but increases the merge depth as $nK/2$, so the depth is smallest near $K\approx\sqrt{2Md_{\mathrm{load}}/n}$, rounded to a power of two and capped at $K=M$. If the hardware cannot accommodate this many registers, the natural choice is the largest $K$ that fits. The extra qubits are only needed temporarily: at the end the flags, ancillas and registers $A_1,\dots,A_{K-1}$ are all in $\ket0$ (Eq.~\eqref{eq:Psi3}), and as such can be used for further computation.
\section{Discussion and Ongoing Work}
We have presented QU-MERGE, a unitary and deterministic method for merging separately
prepared segments of a dataset into a single amplitude-encoded state. Q-MERGE
\cite{butterworth2026qmerge} and the combine-and-conquer method \cite{nmaju2026-hj}
both rely on mid-circuit measurement and feedforward, and Q-MERGE also carries a
success probability that decays with the number of segments. QU-MERGE provides a unitary alternative that keeps 
the flexible trade-off between qubits and depth, at the cost of a constant-factor overhead in gate count.
Because the full circuit is unitary, it can be inverted and used directly inside
algorithms such as amplitude amplification and estimation \cite{brassard2002amplitude}, which these merging methods do not allow.

Numerical benchmarks on real datasets and demonstrations on quantum hardware are
ongoing and will be included in a future version of this work.

\bibliographystyle{unsrtnat}
\bibliography{qumerge}

\clearpage
\appendix
\renewcommand{\thesection}{Appendix \Alph{section}}
\makeatletter\renewcommand{\p@subsection}{}\makeatother
\section{The reflection-based loading step}\label{app:reflection}

Write $\ket{\psi_i}=e^{i\theta_i}\ket{\psi_i^\circ}$ with $r_i=\braket{0|\psi_i^\circ}\ge0$ real. If $r_i=1$ the segment is $\ket0$ up to a phase and no reflection is needed. Otherwise define
\begin{equation}
\ket{h_i}=\frac{\ket{\psi_i^\circ}-\ket{0}}{\sqrt{2(1-r_i)}} .
\end{equation}
Since $\braket{h_i|0}=-\sqrt{(1-r_i)/2}$,
\begin{equation}
\big(I-2\ket{h_i}\!\bra{h_i}\big)\ket{0}=\ket0+\big(\ket{\psi_i^\circ}-\ket{0}\big)=\ket{\psi_i^\circ}.
\end{equation}
If $P_i\ket0=\ket{h_i}$, this reflection is $P_i\Zo P_i^\dagger$ with $\Zo=I-2\ket{0}\!\bra{0}$. Only $\Zo$ needs to be controlled on the flag, because $P_iP_i^\dagger=I$ when the flag is off. The phase $e^{i\theta_i}$ is applied as a phase gate on the flag qubit. If $P_i$ is replaced by a fitted circuit $\tilde P_i$ that prepares $\ket{h_i}$ only approximately, the step prepares an approximation $\ket{\tilde\psi_i}$ when the flag is on, and is still exactly the identity when the flag is off.

The flag-controlled $\Zo$ is a multi-controlled $Z$ on the flag and the $n$ register qubits, with $X$ gates on the register before and after. The AND of the flag and the first $n-1$ register qubits is computed into $n-1$ ancillas, a $CZ$ is applied between the last ancilla and the last register qubit, and the ANDs are uncomputed. With 3 CNOTs per AND (\ref{app:cost}) this uses $6(n-1)+1=6n-5$ CNOT gates.

\section{Constructing the flags}\label{app:flags}

The flags $F_j=\delta_{i,\,bK+j}$ are computed in two stages.
First, unary iteration \cite{babbush2018encoding} over the $m-k$ high bits of $I$ produces the batch bit $g_b=\delta_{\lfloor i/K\rfloor,\,b}$. It keeps one ancilla per bit, holding the AND of the bits read so far, and moves between batches by updating only the ancillas that change.
Second, $g_b$ is split into $K$ flags using the $k$ low bits $J$. Splitting a bit $t$ by an index bit $q$ takes one AND and one CNOT,
\begin{equation}
\ket{t}\ket{0}\xrightarrow{\text{AND}}\ket{t}\ket{t\wedge q}\xrightarrow{\text{CNOT}}\ket{t\wedge\neg q}\ket{t\wedge q}.
\end{equation}
Splitting by each bit of $J$ in turn takes $K-1$ splits in total and gives $F_j=g_b\wedge\delta_{i\bmod K,\,j}=\delta_{i,\,bK+j}$. Running the splits backwards resets the flags.

\section{The merge}\label{app:merge}

After the last batch, branch $i$ holds its segment in $A_j$ with $j=i\bmod K$, and all other preparation registers are empty.
The merge has $k$ levels. At level $\ell=0,\dots,k-1$ the registers are paired as $(A_p,A_c)$, with $p$ a multiple of $2^{\ell+1}$ and $c=p+2^\ell$. Each pair undergoes a bitwise CNOT from $A_c$ into $A_p$ (copy), then bitwise Toffoli gates controlled by $J_\ell$ and $A_p$ that target $A_c$ (erase).
At most one register of each pair is occupied, and in the pair holding the segment it is $A_c$ exactly when $J_\ell=1$. For one qubit of that pair, with $y$ the bit of the segment's basis string,
\begin{align}
J_\ell=1:&\quad (0,y)\xrightarrow{\text{copy}}(y,y)\xrightarrow{\text{erase}}(y,0),\nonumber\\
J_\ell=0:&\quad (y,0)\xrightarrow{\text{copy}}(y,0)\xrightarrow{\text{erase}}(y,0),
\end{align}
and empty pairs stay empty. Each level therefore moves the segment into $A_p$, and after $k$ levels it is in $A_0$ on every branch.

\section{Proof of Proposition~\ref{prop:correct}}\label{app:proof}

We show by induction that before batch $b$ the state is
\begin{equation}
\ket{\Psi^{(b)}}=\sum_{i<bK}\sigma_i\ket{i}_I\ket{\bfz}_F\ket{\tilde\psi_i}_{A_{i\bmod K}}\otimes\bigotimes_{s\neq i\bmod K}\ket{0}_{A_s}
+\sum_{i\ge bK}\sigma_i\ket{i}_I\ket{\bfz}_F\bigotimes_{s=0}^{K-1}\ket{0}_{A_s}.
\end{equation}
This holds for $b=0$ after the index preparation.
In batch $b$, flagging sets $F_{i\bmod K}=1$ on the branches $bK\le i<(b+1)K$ and leaves every other flag at $0$.
By Eq.~\eqref{eq:loadcond}, loading writes $\ket{\tilde\psi_i}$ into the empty register $A_{i\bmod K}$ on each of these branches and acts as the identity wherever the flag is off, including on registers that already hold a segment.
The index is unchanged, so unflagging returns $F$ to $\ket\bfz$, which gives $\ket{\Psi^{(b+1)}}$.
After the last batch, the merge (\ref{app:merge}) moves every segment into $A_0$. \qed

\section{Cost}\label{app:cost}

Every AND in the flags, the merge and the reflection step either computes into a qubit in $\ket0$ or uncomputes one. The Margolus gate \cite{maslov2016relativephase} can therefore be used in place of a Toffoli gate. It uses 3 CNOTs and differs from the Toffoli gate only by a sign on $\ket{101}$ (controls first, target last), an input that never occurs here. This replacement does not apply to Toffoli gates inside a controlled segment circuit, where the target can be in any state.

For $2\le K<M$ the CNOT counts are:
\begin{itemize}
\item \textbf{Index preparation} \cite{Mottonen2004-mk}: $M-2$.
\item \textbf{Loading:} $\sum_iC^{\mathrm{load}}_i$.
\item \textbf{Unary iteration:} $7M/K-12$. There are $M/K-2$ pairs of neighbouring branches below the top level, each needing an AND, a CNOT and the uncomputing AND (7 CNOTs), and the top index bit is copied and uncopied with 2 CNOTs.
\item \textbf{Splitting into flags:} $8M(K-1)/K$, from $K-1$ splits of 4 CNOTs, set and reset in each of the $M/K$ batches.
\item \textbf{Merge:} $4n(K-1)$, from $K-1$ register pairs with one CNOT and one Margolus gate per qubit.
\end{itemize}
These sum to Eq.~\eqref{eq:cnot}.
The qubits are $m$ for the index, $nK$ for the preparation registers, $m-k$ for unary iteration (the last of these becomes $F_0$) and $K-1$ for the other flags, which gives $nK+2m-k+K-1$.

For the depth, the loading steps contribute $\frac{M}{K}d_{\mathrm{load}}$, since those within a batch run in parallel. The depth of the remaining parts is at most their gate count, which is $O(M)$ for the index preparation and all the flags, and $O(nK)$ for the merge. The total depth is therefore $O(\frac{M}{K}d_{\mathrm{load}}+M+nK)$. These scalings also hold for $K=1$, which needs no merge, and for $K=M$, which needs no unary iteration.
In the merge, the $nK/2$ erase gates at level $0$ share the control $J_0$ and run one after another, while different levels overlap, so its depth grows as $nK/2$.
\end{document}